\documentclass[aps,prb,twocolumn,superscriptaddress,floatfix,amsmath,amssymb,nofootinbib]{revtex4-2}

\usepackage[utf8]{inputenc}
\usepackage[T1]{fontenc}
\usepackage{graphicx}
\usepackage{bm}
\usepackage{color}
\usepackage{booktabs}
\usepackage[colorlinks=true,allcolors=blue]{hyperref}

\begin{document}

\title{Composition-Driven Perpendicular Magnetic Anisotropy in Potentiostatically Electrodeposited $\mathrm{Co}_{1-x}\mathrm{Tb}_{x}$ Thin Films}

\author{R. E. C. R. Rodrigues}
\affiliation{Laboratory of Spintronics and Nanomagnetism (LabSpiN), Departamento de F\'{i}sica, Universidade Federal de Vi\c{c}osa, Vi\c{c}osa, 36570-900, Minas Gerais, Brazil}

\author{H. A. Teixeira}
\affiliation{Laboratory of Spintronics and Nanomagnetism (LabSpiN), Departamento de F\'{i}sica, Universidade Federal de Vi\c{c}osa, Vi\c{c}osa, 36570-900, Minas Gerais, Brazil}

\author{M. A. Xavier}
\affiliation{Laboratory of Spintronics and Nanomagnetism (LabSpiN), Departamento de F\'{i}sica, Universidade Federal de Vi\c{c}osa, Vi\c{c}osa, 36570-900, Minas Gerais, Brazil}

\author{D. G. Costa}
\affiliation{Departamento de Qu\'{i}mica, Universidade Federal de Vi\c{c}osa, Vi\c{c}osa, 36570-900, Minas Gerais, Brazil}

\author{T. J. Oliveira}
\affiliation{Departamento de F\'{i}sica, Universidade Federal de Vi\c{c}osa, Vi\c{c}osa, 36570-900, Minas Gerais, Brazil}

\author{C. I. L. Araujo}
\email{dearaujo@ufv.br}
\affiliation{Laboratory of Spintronics and Nanomagnetism (LabSpiN), Departamento de F\'{i}sica, Universidade Federal de Vi\c{c}osa, Vi\c{c}osa, 36570-900, Minas Gerais, Brazil}

\begin{abstract}
Electrodeposition offers a cost-effective and scalable pathway for synthesizing rare-earth--transition-metal (RE--TM) thin films with tailored magnetic properties. Here, we report a joint experimental and theoretical study on $\mathrm{Co}_{1-x}\mathrm{Tb}_{x}$ thin films electrodeposited on $\mathrm{Si(111)}$ under potentiostatic control ($-1.10\,\mathrm{V}$ to $-1.50\,\mathrm{V}$ vs.\ Ag/AgCl), spanning compositions from pure Co ($x=0$) up to $65\,\mathrm{at.\%}$ Tb ($x=0.65$). Grazing-incidence X-ray diffraction (GIXRD) and cross-sectional bright-field scanning transmission electron microscopy (STEM-BF) with two-dimensional fast Fourier transform (2D FFT) analysis reveal a macroscopically X-ray amorphous film composed of ultrafine crystalline nanodomains ($5\text{--}12\,\mathrm{nm}$, $d \approx 2.05\text{--}2.10\,\text{\AA}$) embedded in a predominantly amorphous matrix above a $\sim 3.5\,\mathrm{nm}$ native $\mathrm{SiO}_2$ interlayer. This preserved short-range local atomic coordination underpins our spin-polarized Density Functional Theory (DFT) calculations, which reveal metallic behavior with strong $3d$--$4f$ orbital hybridization near the Fermi energy as the microscopic origin of the magnetic ordering. Vibrating sample magnetometry (VSM) and magnetic force microscopy (MFM) demonstrate a composition-driven anisotropy transition: while Co-rich ($x=0$) and Tb-rich ($x=0.65$) films exhibit in-plane magnetization, intermediate compositions ($x=0.22, 0.28$) display robust perpendicular magnetic anisotropy (PMA). Furthermore, spatial cross-correlation between AFM topography and MFM domain patterns, validated by GPU-accelerated MuMax3 micromagnetic simulations incorporating realistic surface profiles, demonstrates that surface mounded features actively pin magnetic domain boundaries at peak tops. These findings establish potentiostatic electrodeposition as a versatile, low-cost strategy for engineering magnetic anisotropy and domain architecture in RE--TM thin films for advanced spintronic and memory applications.
\end{abstract}

\maketitle

\section{Introduction}

Alloys based on transition metals (TM) and heavy rare earths (RE) are well known to exhibit strong perpendicular magnetic anisotropy (PMA), a key requirement for high-density data storage and advanced spintronic devices~\cite{1,3,4,12,15,30, stebliy2023nonuniform}. The indirect antiferromagnetic exchange coupling between the itinerant $3d$ electrons of TM elements (Fe, Co, Ni) and the localized $4f$ electrons of heavy RE elements (Gd, Tb, Ho) promotes an antiparallel alignment between the two magnetic sublattices, giving rise to ferrimagnetic order~\cite{2,13}. Among these systems, cobalt--terbium ($\mathrm{Co\text{--}Tb}$) alloys stand out because their PMA and net magnetization can be widely tuned by varying film composition, thickness, or temperature~\cite{1,3,4,12,30, tang2018controllable}.

In $\mathrm{Co\text{--}Tb}$ alloys, $\mathrm{Tb}^{3+}$ ions carry a large localized $4f$ magnetic moment with strong unquenched orbital angular momentum, which underpins the strong spin--orbit coupling and single-ion anisotropy responsible for PMA, whereas Co exhibits a smaller itinerant $3d$ moment~\cite{2,13}. Because the Co and Tb sublattices couple antiferromagnetically with unequal magnetic moments, the alloy displays a magnetic compensation point at a critical composition (and temperature) where the opposing sublattice magnetizations cancel each other out, resulting in zero net magnetization~\cite{3,4,12,30}. Approaching this compensation point is typically accompanied by a sharp divergence in coercivity ($H_c$); in Co-rich compositions (below the compensation Tb content), the Co sublattice dominates the net magnetization, whereas in Tb-rich compositions, the Tb sublattice prevails.

The reduced net saturation magnetization, weak stray dipolar fields, and ultrafast spin dynamics of ferrimagnets offer major advantages over conventional ferromagnets for spintronic applications~\cite{7,27,28}. Furthermore, near the magnetic compensation point, $\mathrm{Co\text{--}Tb}$ thin films are prime candidates for energy-efficient all-optical switching (AOS) and for hosting thermally stable topological spin textures, such as magnetic skyrmions, making them highly attractive for next-generation non-volatile magnetic memories~\cite{3,6,14,27,28,30,33,36}.

A key advantage of $\mathrm{Co\text{--}Tb}$ alloys is their ability to accommodate a wide compositional range without macroscopic phase segregation, enabled by their tendency to form disordered amorphous or nanocrystalline matrices whose local atomic coordination governs the magnetic anisotropy~\cite{1,12,15}. Conventionally, $\mathrm{Co\text{--}Tb}$ thin films are fabricated via vacuum-based physical vapor deposition techniques, such as magnetron sputtering~\cite{1,12}, thermal evaporation~\cite{37}, and ion-beam sputtering~\cite{35}. In contrast, electrochemical deposition provides a cost-effective, room-temperature, and scalable alternative capable of coating complex geometries without requiring high-vacuum infrastructure.

Electrodeposition enables precise compositional tuning of metallic alloys via electrochemical control~\cite{39,41, sirtori2011unusually}, facilitating the fabrication of microdevices~\cite{40,43}, nanoparticles~\cite{42}, and functional thin films. In this work, we synthesize $\mathrm{Co}_{1-x}\mathrm{Tb}_{x}$ thin films on $\mathrm{Si(111)}$ substrates by potentiostatic electrodeposition across a controlled range of applied potentials. By combining grazing-incidence X-ray diffraction (GIXRD), cross-sectional high-resolution scanning transmission electron microscopy (STEM-BF/2D FFT), first-principles density functional theory (DFT) calculations, vibrating sample magnetometry (VSM), magnetic force microscopy (MFM), and micromagnetic simulations, we elucidate how deposition potential governs alloy composition, local nanoscale atomic order, magnetic domain morphology, and composition-driven PMA.

\section{Experimental and Theoretical Details}

\subsection{Synthesis and Characterization}

The $\mathrm{Co\text{--}Tb}$ thin films investigated in this work were electrodeposited using a potentiostat VersaSTAT 3 (Princeton Applied Research, AMETEK) connected to a three-electrode electrochemical cell, consisting of a platinum counter electrode, an Ag/AgCl reference electrode, and an $n$-type silicon $(111)$ substrate as the working electrode, with a resistivity of $0.010\text{--}0.015~\Omega\cdot\mathrm{cm}$. The silicon substrate was attached to a stainless steel plate using a small amount of gallium--indium alloy applied to its rough side. The deposition area of $0.283~\mathrm{cm}^2$ was defined using adhesive tape. The films were obtained from aqueous solutions. For the $\mathrm{Co\text{--}Tb}$ alloys, the electrolyte bath consisted of $20~\mathrm{mM}$ $\mathrm{TbCl}_3$, $2~\mathrm{mM}$ $\mathrm{CoSO}_4$, and $50~\mathrm{mM}$ $\mathrm{H}_3\mathrm{BO}_3$. With this composition, stable deposits of cobalt and terbium were obtained without pH adjustment, as reported in previous study~\cite{8, li2009electrochemical}.

Chemical characterization was carried out using a JEOL JSM-6010LA scanning electron microscope equipped with energy-dispersive X-ray spectroscopy (EDS). The long-range structural properties were analyzed via grazing-incidence X-ray diffraction (GIXRD) using a Bruker D8 Discover diffractometer with $\mathrm{Cu\,K}\alpha$ radiation ($\lambda = 1.5418~\text{\AA}$) over the range $2\theta = 20^\circ\text{--}80^\circ$. To investigate the film--substrate interface and local nanoscale atomic order, cross-sectional bright-field scanning transmission electron microscopy (STEM-BF) was performed at an accelerating voltage of $300~\mathrm{kV}$ using a \textit{Thermo Fisher Titan cubed Themis} microscope, with two-dimensional fast Fourier transform (2D FFT) patterns and radial intensity profiles processed using Velox software. Surface morphological characterization was performed using a TESCAN MIRA field-emission scanning electron microscope (FEG-SEM). Magnetic contrast and surface topography images were obtained via magnetic force microscopy (MFM) and atomic force microscopy (AFM) using a NANOSURF microscope, and magnetization curves were measured using a Lake Shore vibrating sample magnetometer (VSM).

\subsection{First-Principles DFT Calculations}
\label{sec:methodology}

Density functional theory (DFT) calculations were performed using the Quantum ESPRESSO package~\cite{giannozzi2009quantum}. Fully relativistic, norm-conserving pseudopotentials were employed, including the Tb $4f$ electrons explicitly in the valence configuration. The exchange-correlation functional was treated within the Local Spin Density Approximation (LSDA), using a plane-wave kinetic energy cutoff of $80~\mathrm{Ry}$ and an $8\times8\times8$ Monkhorst--Pack $k$-point grid.

The calculations included non-collinear spin polarization and spin--orbit coupling (SOC), allowing the magnetic moments to be treated as vector quantities. Initial spin configurations were chosen with the Tb and Co sublattices aligned antiparallel, consistent with the expected ferrimagnetic ordering, with initial magnetization parameters set to approximately $+0.82$ for Tb and $-0.18$ for Co. To account for the localized character of the Tb $4f$ states, the LSDA+$U$ approach was employed with $U_{\mathrm{eff}}=7.0~\mathrm{eV}$ for Tb, while no Hubbard correction was applied to Co ($U_{\mathrm{Co}}=0~\mathrm{eV}$) given the itinerant nature of its $3d$ bands in these metallic intermetallics.

\section{Results and Discussions}

\subsection{Electrochemical Growth and Compositional Control}

\begin{figure}[bht!]
\centering
\includegraphics[width=1\linewidth]{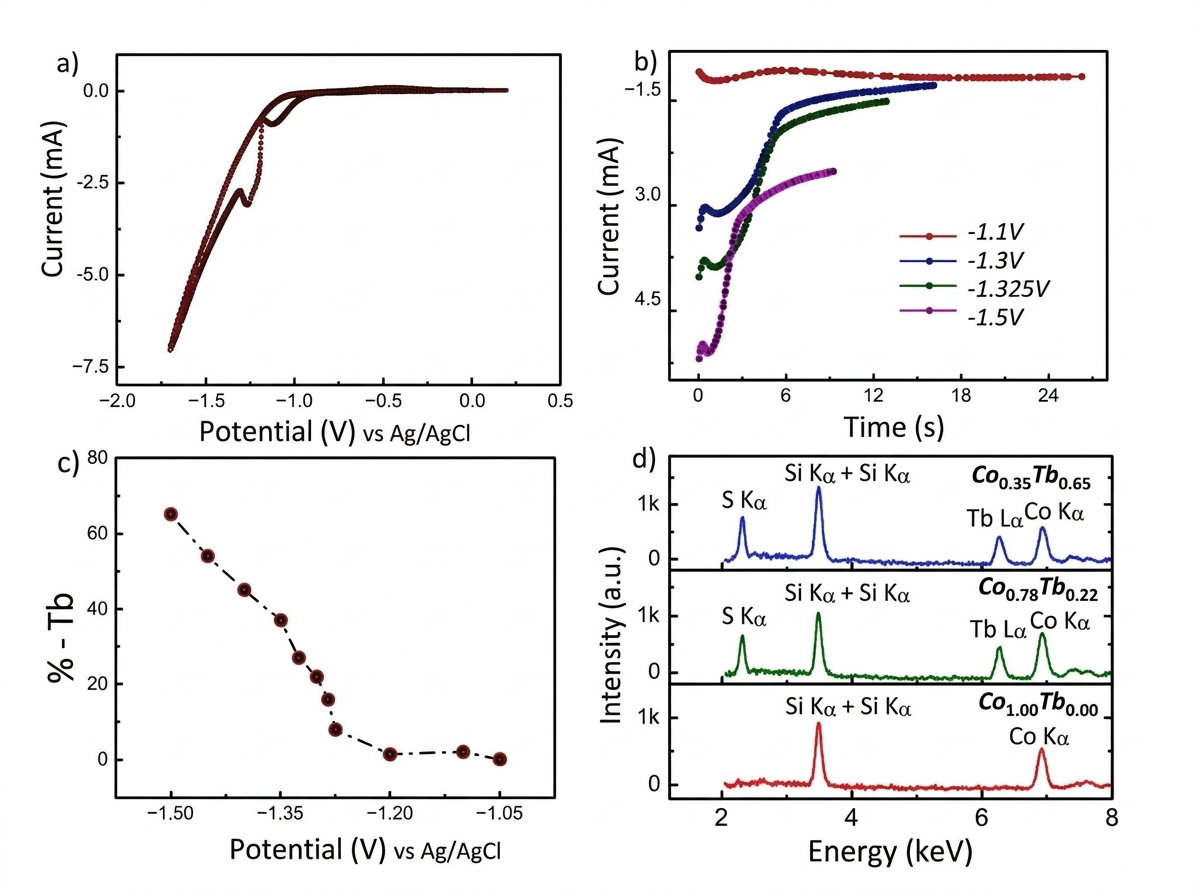}
\caption{\label{fig:Fig1}(a) Cyclic voltammogram of the $n$-type $\mathrm{Si(111)}$ substrate in the $\mathrm{Co\text{--}Tb}$ electrolyte bath; (b) chronoamperometric current transients recorded at applied potentials of $-1.10\,\mathrm{V}$, $-1.30\,\mathrm{V}$, $-1.325\,\mathrm{V}$, and $-1.50\,\mathrm{V}$ vs.\ Ag/AgCl; (c) atomic percentage of Tb determined by EDS as a function of the deposition potential; and (d) representative EDS spectra for $\mathrm{Co}$ ($x = 0$), $\mathrm{Co}_{0.78}\mathrm{Tb}_{0.22}$ ($x = 0.22$), and $\mathrm{Co}_{0.35}\mathrm{Tb}_{0.65}$ ($x = 0.65$).}
\end{figure}

Figure~\ref{fig:Fig1}a shows the cyclic voltammogram recorded on the $n$-type $\mathrm{Si(111)}$ substrate in the aqueous $\mathrm{Co^{2+}}$--$\mathrm{Tb^{3+}}$ electrolyte bath. During the cathodic scan, negligible current is observed down to approximately $-0.95\,\mathrm{V}$ vs.\ Ag/AgCl, followed by a first reduction peak centered near $-1.10\,\mathrm{V}$ that corresponds to the onset of metallic cobalt deposition ($\mathrm{Co^{2+}} + 2e^{-} \rightarrow \mathrm{Co}^{0}$) and exhibits a characteristic nucleation loop upon scan reversal. At more negative potentials, a second pronounced cathodic peak emerges around $-1.26\,\mathrm{V}$, followed by a steep increase in cathodic current below $-1.35\,\mathrm{V}$, marking the induced co-deposition of terbium alongside cobalt reduction and concomitant hydrogen evolution.

Guided by the voltammetric response, potentiostatic depositions were performed at selected potentials, yielding the chronoamperometric current transients shown in Figure~\ref{fig:Fig1}b. At $-1.10\,\mathrm{V}$, the cathodic current remains low and nearly constant ($\approx -1.2\,\mathrm{mA}$), consistent with controlled growth by charge transfer and low nucleation density typical of pure Co deposition~\cite{34}. At $-1.30\,\mathrm{V}$ and $-1.325\,\mathrm{V}$, the transients display an initial cathodic current spike within the first $\sim 1\text{--}2\,\mathrm{s}$, associated with double-layer charging and three dimensional nucleation, followed by a decay in current magnitude toward a diffusion limited steady-state plateau, reflecting progressive co-nucleation of Co and initial incorporation of Tb~\cite{11,32}. At $-1.50\,\mathrm{V}$, a much larger initial cathodic current ($\approx -5.5\,\mathrm{mA}$) and higher steady-state current are observed, indicating high-density instantaneous nucleation and accelerated co-deposition accompanied by substantial Tb incorporation~\cite{20,32}.

The resulting film compositions quantified by EDS are summarized in Figure~\ref{fig:Fig1}c. The atomic fraction of Tb increases monotonically as the applied potential becomes more negative: while deposits grown at $-1.05\,\mathrm{V}$ to $-1.20\,\mathrm{V}$ consist essentially of pure Co ($0\text{--}2\,\mathrm{at.\%}$ Tb), a steep enrichment occurs between $-1.28\,\mathrm{V}$ and $-1.50\,\mathrm{V}$. Specifically, films deposited at $-1.10\,\mathrm{V}$, $-1.30\,\mathrm{V}$, $-1.325\,\mathrm{V}$, and $-1.50\,\mathrm{V}$ yielded Tb contents of approximately $0\,\mathrm{\%}$ ($\mathrm{Co}$), $22\,\mathrm{\%}$ ($\mathrm{Co}_{0.78}\mathrm{Tb}_{0.22}$), $28\,\mathrm{\%}$ ($\mathrm{Co}_{0.72}\mathrm{Tb}_{0.28}$), and $65\,\mathrm{\%}$ ($\mathrm{Co}_{0.35}\mathrm{Tb}_{0.65}$), respectively. Representative EDS spectra in Figure~\ref{fig:Fig1}d confirm the progressive incorporation of Tb into the cobalt matrix, clearly displaying the characteristic $\mathrm{Tb}\,L\alpha$ emission line at $\approx 6.27\,\mathrm{keV}$ alongside the $\mathrm{Co}\,K\alpha$ peak at $\approx 6.93\,\mathrm{keV}$ (as well as lower-energy transitions below $4\,\mathrm{keV}$), while no Tb signal is detected in the film deposited at $-1.10\,\mathrm{V}$.

\subsection{Surface Morphology and Nanoscale Structural Characterization}

\begin{figure}[hbt!]
\centering
\includegraphics[width=1\linewidth]{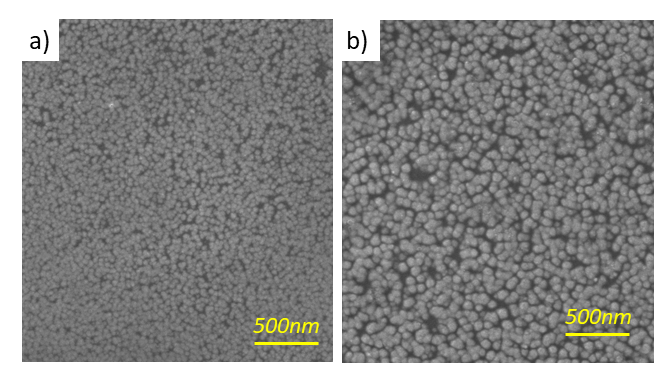}
\caption{\label{fig:Fig2}Top-view field-emission scanning electron microscopy (FEG-SEM) micrographs of electrodeposited $\mathrm{Co}_{1-x}\mathrm{Tb}_{x}$ thin films grown at applied potentials of (a) $-1.10\,\mathrm{V}$ ($x = 0.02$, near pure Co) and (b) $-1.30\,\mathrm{V}$ ($x = 0.22$, $\mathrm{Co}_{0.78}\mathrm{Tb}_{0.22}$). The yellow scale bars correspond to $500\,\mathrm{nm}$.}
\end{figure}

The top-view FEG-SEM micrographs in Figure~\ref{fig:Fig2} directly corroborate the evolution of the growth kinetics and surface topography across the transition from pure Co to the perpendicular-anisotropy $\mathrm{Co}_{0.78}\mathrm{Tb}_{0.22}$ regime. For the film electrodeposited at $-1.10\,\mathrm{V}$ ($x = 0.02$, Figure~\ref{fig:Fig2}a), the surface consists of a dense, continuous array of ultrafine, uniformly packed spheroidal grains with typical lateral diameters of $\sim 40\text{--}70\,\mathrm{nm}$, consistent with steady, charge-transfer-controlled growth without excessive three-dimensional mounding. In contrast, upon applying a more negative potential of $-1.30\,\mathrm{V}$ ($x = 0.22$, Figure~\ref{fig:Fig2}b), the co-deposition of Tb alongside enhanced hydrogen evolution promotes pronounced three-dimensional nodular coarsening and clustering, yielding well-defined sub-micrometric mounds ($\sim 100\text{--}160\,\mathrm{nm}$) separated by deeper intergranular valleys. This increased topographic relief directly accounts for the higher surface roughness measured by AFM for the $x = 0.22$ film and establishes the characteristic mounded landscape that governs magnetic domain-wall pinning in the intermediate-composition films.

\begin{figure*}[hbt!]
\centering
\includegraphics[width=1\linewidth]{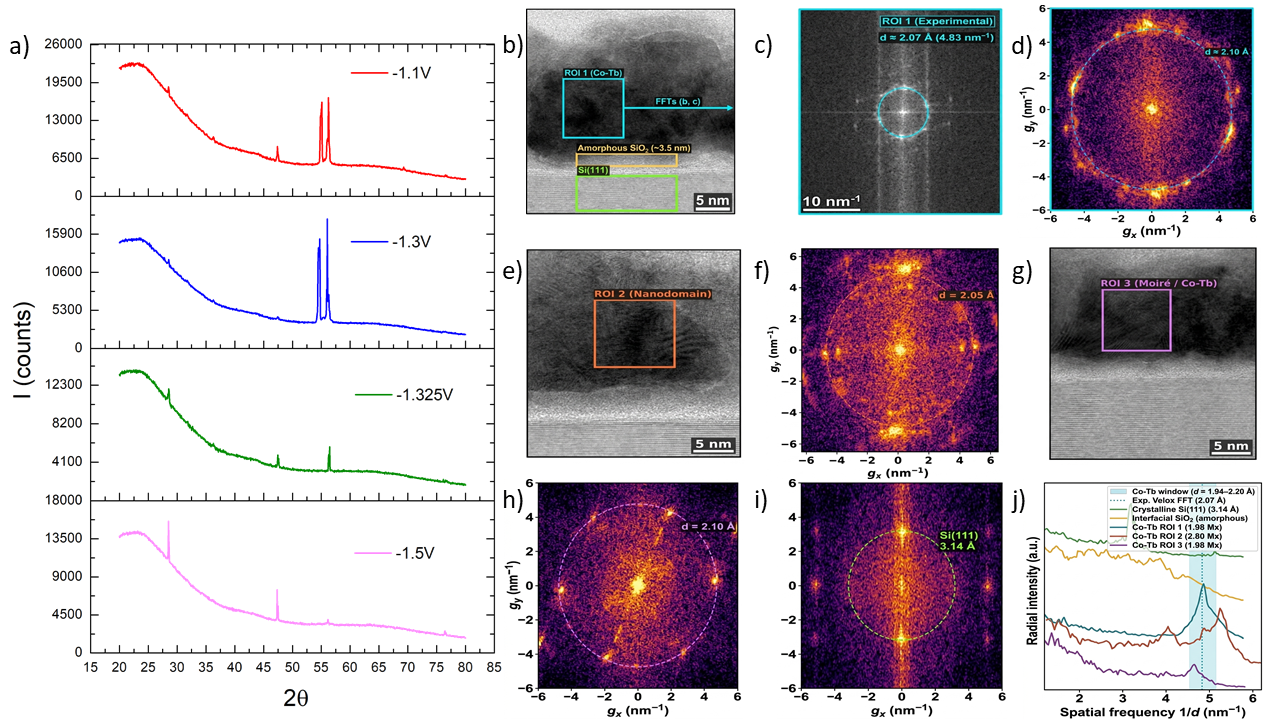}
\caption{\label{fig:xrd_stem_fft}Structural and microstructural characterization of electrodeposited $\mathrm{Co\text{--}Tb}$ films on $\mathrm{Si(111)}$ substrates. \textbf{(a)} Grazing-incidence X-ray diffraction (GIXRD) patterns ($I$ vs.\ $2\theta$) of $\mathrm{Co\text{--}Tb}$ films deposited at different applied potentials ($-1.1\,\mathrm{V}$, $-1.3\,\mathrm{V}$, $-1.325\,\mathrm{V}$, and $-1.5\,\mathrm{V}$). The broad halo centered near $2\theta \approx 22.8^\circ$ arises from the amorphous native $\mathrm{SiO}_2$/background contribution, whereas the sharp reflections originate from the $\mathrm{Si(111)}$ substrate; the vertical gray shaded region ($2\theta \approx 41^\circ\text{--}47^\circ$, corresponding to $d \approx 1.94\text{--}2.20\,\text{\AA}$ for $\mathrm{Cu\,K}\alpha$ radiation) highlights the expected angular window for metallic $\mathrm{Co\text{--}Tb}$ Bragg reflections, confirming the absence of long-range crystalline intermetallic peaks. \textbf{(b)} Cross-sectional bright-field STEM (STEM-BF) micrograph showing the crystalline $\mathrm{Si(111)}$ substrate, the $\sim 3.5\,\mathrm{nm}$ amorphous native $\mathrm{SiO}_2$ interlayer, and the dark Z-contrast $\mathrm{Co\text{--}Tb}$ film, highlighting region of interest 1 (ROI~1) linked to \textbf{(c)} the experimental Velox 2D fast Fourier transform (FFT) ($d \approx 2.07\,\text{\AA}$, $1/d = 4.83\,\mathrm{nm}^{-1}$) and \textbf{(d)} the calibrated 2D FFT ($d \approx 2.10\,\text{\AA}$). \textbf{(e)} Higher-magnification STEM-BF image highlighting an ultrafine ordered nanodomain (ROI~2) and \textbf{(f)} its corresponding 2D FFT ($d \approx 2.05\,\text{\AA}$). \textbf{(g)} STEM-BF image exhibiting Moir\'e interference fringes within the $\mathrm{Co\text{--}Tb}$ layer (ROI~3) and \textbf{(h)} its 2D FFT ($d \approx 2.10\,\text{\AA}$), showing diffuse rings decorated with weak, randomly oriented spots characteristic of an amorphous matrix containing short-range atomic order and ultrafine nanodomains. \textbf{(i)} Reference 2D FFT of the single-crystalline $\mathrm{Si(111)}$ substrate displaying sharp periodic reflections ($d_{111} = 3.14\,\text{\AA}$, $1/d = 3.19\,\mathrm{nm}^{-1}$). \textbf{(j)} Integrated radial FFT intensity profiles $I(1/d)$ comparing crystalline $\mathrm{Si(111)}$, interfacial amorphous $\mathrm{SiO}_2$, and $\mathrm{Co\text{--}Tb}$ ROIs~1--3 across the characteristic $\mathrm{Co\text{--}Tb}$ interplanar spacing window ($d \approx 1.94\text{--}2.20\,\text{\AA}$).}
\end{figure*}

Grazing-incidence X-ray diffraction (GIXRD) analysis of the electrodeposited $\mathrm{Co\text{--}Tb}$ films across all applied potentials ($-1.1\,\mathrm{V}$, $-1.3\,\mathrm{V}$, $-1.325\,\mathrm{V}$, and $-1.5\,\mathrm{V}$) reveals a macroscopically X-ray amorphous structure, as shown in Fig.~\ref{fig:xrd_stem_fft}(a). The broad diffuse halo centered near $2\theta \approx 22.8^\circ$ originates from the amorphous native $\mathrm{SiO}_2$ interlayer and grazing-incidence background scattering, whereas the sharp diffraction peaks observed near $28.4^\circ$, $47.4^\circ$, $55.2^\circ\text{--}56.4^\circ$, and $69.3^\circ$ correspond to reflections from the underlying single-crystalline $\mathrm{Si(111)}$ wafer rather than crystalline $\mathrm{Co\text{--}Tb}$ phases. Within the expected angular window for metallic $\mathrm{Co\text{--}Tb}$ intermetallic reflections ($2\theta \approx 41^\circ\text{--}47^\circ$, corresponding to interplanar spacings $d \approx 1.94\text{--}2.20\,\text{\AA}$ for $\mathrm{Cu\,K}\alpha$ radiation, shaded in gray), no distinct Bragg peaks are detected for any deposition potential, confirming the absence of long-range crystalline order regardless of Tb content.

To probe the local atomic arrangement below the coherence limit of X-ray diffraction, cross-sectional bright-field scanning transmission electron microscopy (STEM-BF) was performed [Figs.~\ref{fig:xrd_stem_fft}(b)--\ref{fig:xrd_stem_fft}(j)]. The micrographs reveal a continuous $\sim 3.5\,\mathrm{nm}$ amorphous native $\mathrm{SiO}_2$ layer separating the crystalline $\mathrm{Si(111)}$ substrate ($d_{111} = 3.14\,\text{\AA}$) from the dark Z-contrast $\mathrm{Co\text{--}Tb}$ film, thereby preventing epitaxial growth. Within the $\mathrm{Co\text{--}Tb}$ layer, ultrafine crystalline nanodomains with characteristic dimensions of $5\text{--}12\,\mathrm{nm}$ exhibiting localized lattice fringes ($d \approx 1.95\text{--}2.15\,\text{\AA}$) and Moir\'e interference patterns are embedded in a predominantly amorphous matrix.

This nanoscale architecture is corroborated by two-dimensional fast Fourier transform (2D FFT) analysis. In contrast to the sharp, discrete periodic spots of the single-crystalline $\mathrm{Si(111)}$ substrate [$1/d = 3.19\,\mathrm{nm}^{-1}$, Fig.~\ref{fig:xrd_stem_fft}(i)], both the experimental Velox 2D FFT [$d \approx 2.07\,\text{\AA}$, $1/d = 4.83\,\mathrm{nm}^{-1}$, Fig.~\ref{fig:xrd_stem_fft}(c)] and the calibrated 2D FFTs across different regions of interest [ROIs~1--3, $d \approx 2.05\text{--}2.10\,\text{\AA}$, Figs.~\ref{fig:xrd_stem_fft}(d), \ref{fig:xrd_stem_fft}(f), and \ref{fig:xrd_stem_fft}(h)] display azimuthally isotropic diffuse rings decorated with weak, randomly oriented arcs and spots. Consistently, the integrated radial intensity profiles $I(1/d)$ [Fig.~\ref{fig:xrd_stem_fft}(j)] exhibit a broad band spanning $1/d \approx 4.55\text{--}5.15\,\mathrm{nm}^{-1}$ ($d \approx 1.94\text{--}2.20\,\text{\AA}$). This nanocrystalline--amorphous microstructure accounts for the absence of sharp metallic Bragg reflections in GIXRD, as $5\text{--}12\,\mathrm{nm}$ domains dispersed in an amorphous matrix lack sufficient long-range coherence, while confirming the preservation of short- and medium-range local atomic coordination assumed in our DFT calculations.

\subsection{Composition-Driven Perpendicular Magnetic Anisotropy}

\begin{figure}[hbt!]
\centering
\includegraphics[width=0.95\linewidth]{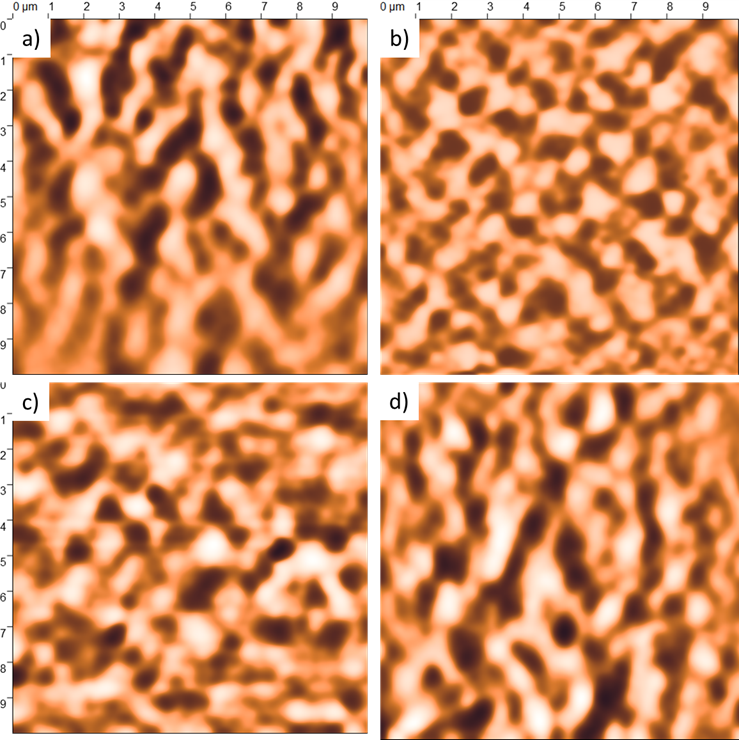}
\caption{\label{fig:Fig4}Magnetic force microscopy (MFM) images of $\mathrm{Co}_{1-x}\mathrm{Tb}_{x}$ thin films for: (a) $x = 0$, (b) $x = 0.22$, (c) $x = 0.28$, and (d) $x = 0.65$.}
\end{figure}

The MFM micrographs show variations in magnetic behavior associated with the terbium content in $\mathrm{Co}_{1-x}\mathrm{Tb}_{x}$ alloys. For samples rich in Co or Tb (Figures~\ref{fig:Fig4}a and~\ref{fig:Fig4}d), a clear in-plane anisotropy is observed, with elongated magnetic domains aligned parallel to the surface. In contrast, the samples with $22\,\mathrm{\%}$ ($x = 0.22$) and $28\,\mathrm{\%}$ ($x = 0.28$) Tb, shown in Figures~\ref{fig:Fig4}b and~\ref{fig:Fig4}c, respectively, exhibit signs of out-of-plane anisotropy, manifested by more isotropic and localized domains. This is consistent with the increased terbium concentration, known to induce perpendicular magnetization in $\mathrm{Co\text{--}Tb}$ alloys~\cite{1,4,12}. Thus, the variation in the morphology of the magnetic domains reflects the competition between the magnetocrystalline anisotropies of Co and Tb, modulated by the electrochemical growth conditions.

\begin{figure}[hbt!]
\centering
\includegraphics[width=\linewidth]{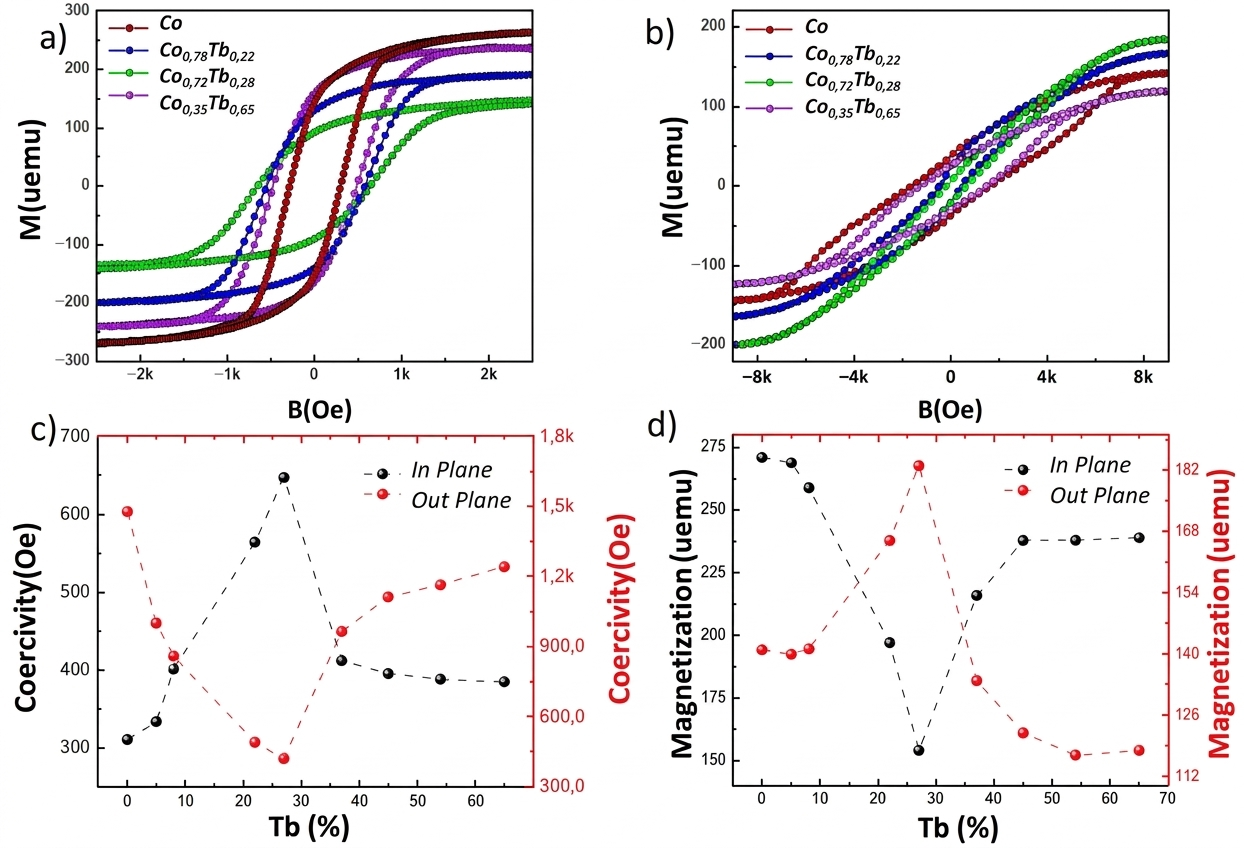}
\caption{\label{fig:Fig5}Magnetic hysteresis curves obtained by VSM for $\mathrm{Co}_{1-x}\mathrm{Tb}_{x}$ films measured: (a) in-plane; (b) out-of-plane; magnetic measurements as a function of terbium concentration acquired both in-plane and out-of-plane: (c) coercivity; (d) magnetization.}
\end{figure}

The hysteresis loops obtained via vibrating sample magnetometry (VSM), shown in Figure~\ref{fig:Fig5}a, correspond to measurements with the magnetic field applied in the plane of the film. High magnetization and low coercivity are observed, especially for pure cobalt, consistent with its ferromagnetic behavior. For the $\mathrm{Co}_{0.78}\mathrm{Tb}_{0.22}$ and $\mathrm{Co}_{0.72}\mathrm{Tb}_{0.28}$ alloys, an increase in coercivity is observed, suggesting the emergence of new anisotropic contributions. The out-of-plane measurements in Figure~\ref{fig:Fig5}b reveal a progressive increase in both coercivity and remanent magnetization with increasing terbium concentration, notably in the $\mathrm{Co}_{0.78}\mathrm{Tb}_{0.22}$ and $\mathrm{Co}_{0.72}\mathrm{Tb}_{0.28}$ films. This trend is indicative of the development of perpendicular magnetic anisotropy (PMA), attributed to the antiferromagnetic exchange interaction between the itinerant $3d$ electrons of Co and the localized $4f$ electrons of Tb, which results in a uniaxial anisotropy favoring out-of-plane magnetization~\cite{1,3,4,35}.

Figures~\ref{fig:Fig5}c and~\ref{fig:Fig5}d show the dependence of coercivity and saturation magnetization on terbium content ($\%\text{-Tb}$) for both in-plane and out-of-plane configurations.

\subsection{Topographic Pinning of Magnetic Domains: AFM/MFM and Micromagnetic Modeling}

\begin{figure}[tb!]
\centering
\includegraphics[width=0.95\linewidth]{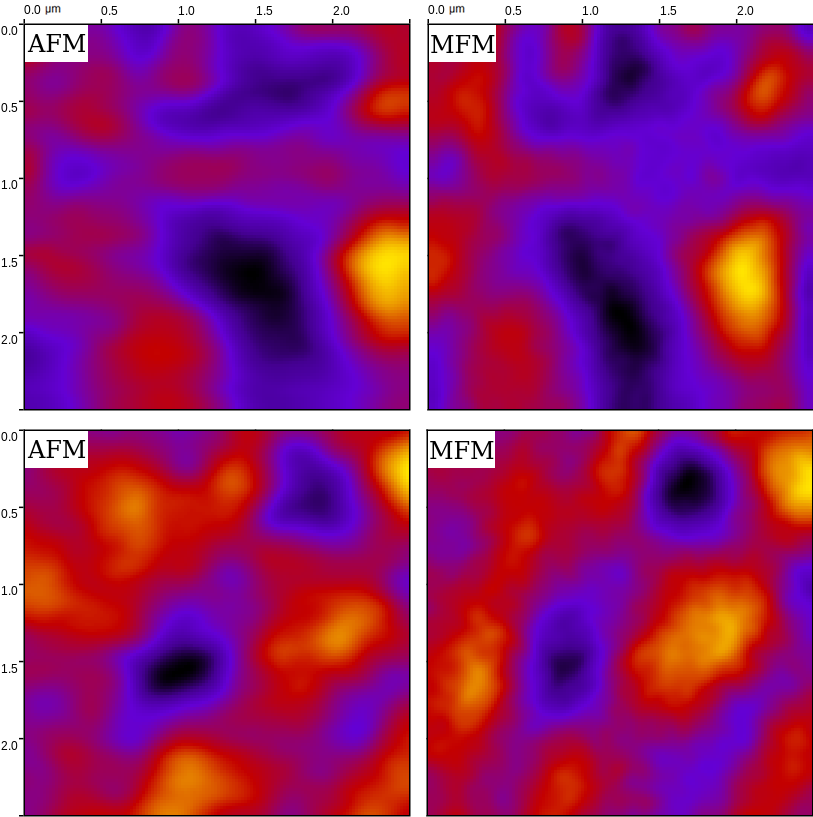}
\caption{\label{fig:FigAFMxMFM}Comparison between same-region AFM (left panels) and MFM (right panels) images of $\mathrm{Co}_{1-x}\mathrm{Tb}_{x}$ thin films for: $x = 0$ (top panels) and $x = 0.28$ (bottom panels).}
\end{figure}

A close look at the films' surfaces, measured via AFM, reveals a clear correlation between the local topography and the MFM contrast. This is quite evident in the comparison of AFM and MFM heatmaps presented in Figure~\ref{fig:FigAFMxMFM}, where regions with weak and strong magnetic signals (corresponding to dark and bright colors, respectively) correlate closely with topographical valleys and hills. Importantly, these regions have very similar areas, demonstrating that the dimensions of the magnetic domains are dictated by the surface features (i.e., the sizes of valleys and mounds). This suggests that the magnetic structure of these materials can be tuned by controlling the surface morphology, which is highly appealing for technological applications.

To quantify the degree of correlation between the height $h$ and the MFM signal $m$ at each point of the corresponding images, we calculated their Pearson correlation coefficient:
\begin{equation}
r = \frac{\langle m h \rangle - \langle m \rangle\langle h \rangle}{\sqrt{\langle m^2 \rangle - \langle m \rangle^2} \sqrt{\langle h^2 \rangle - \langle h \rangle^2}},
\label{PearsonCC}
\end{equation}
where $\langle \cdots \rangle$ denotes the spatial average over the $N\times N$ pixels of the images. To estimate the uncertainty of this coefficient, we calculated it for $128\times 128$-pixel sub-images (with a lateral size of $2.5\,\mu\mathrm{m}$, corresponding to those depicted in Fig.~\ref{fig:FigAFMxMFM}) extracted from the original $512 \times 512$ images. The resulting values are $r = 0.26(7)$ for $x = 0$, $r = 0.0(1)$ for $x = 0.22$, $r = 0.5(1)$ for $x = 0.28$, and $r = 0.45(3)$ for $x = 0.65$. Although these values are low, considering the nature of these measurements, they indicate a significant degree of correlation. The exception is the $\mathrm{Co}_{1-x}\mathrm{Tb}_{x}$ film for $x = 0.22$, which is the sample exhibiting the largest roughness, with a surface characterized by a few narrow, high mounds. This is likely a primary reason for the apparent lack of correlation between the surface heights and the measured magnetic contrast.

Moreover, it is clearly visible in Figure~\ref{fig:FigAFMxMFM} that, despite the similarity between the magnetic and topographic domains, the locations of their respective maxima and minima do not strictly coincide. Instead, the magnetic extrema are shifted to the left relative to the corresponding topographic extrema. Since highly correlated images would yield $r \approx 1$, this spatial phase shift helps explain the relatively moderate correlation coefficients found here. To verify this, we calculated the correlations by varying the relative positions of the image centers and discarding their non-overlapping borders. Indeed, depending on the relative displacement, we found larger values of $r$ compared to those reported above for the center-to-center alignment. This increase in $r$ is particularly notable in the sample for $x = 0.22$, where it rises to $r = 0.28(9)$ when considering the maximal values found for each set of sub-images. Furthermore, these phase shifts indicate that the magnetic domain boundaries tend to form approximately at the tops of the surface mounds.

To better understand and confirm the effect of the surface topography on the magnetic properties of the $\mathrm{Co}_{1-x}\mathrm{Tb}_{x}$ samples near the compensation point (i.e., for $x = 0.28$ and $x = 0.22$), we performed micromagnetic simulations of these systems using the GPU-accelerated software package MuMax3~\cite{Vansteenkiste}. To account for the surface roughness in the simulations, the grid (of dimensions $L\times L \times H_{\max}$) was divided into two regions:
\begin{itemize}
\item Region~1 starts at the bottom of the grid, and each of its columns (denoted by indices $ij$) ends at a different grid height $h_{ij} \in \mathbb{Z}$, depending on the surface profile $\{h_{ij}\}$ under consideration;
\item Region~2 simulates the vacuum, meaning the magnetic moments are set to zero in this part of the grid, and extends from height $h_{ij}+1$ to $H_{\max}$.
\end{itemize}
We set $H_{\max} = \max[\{h_{ij}\}] + 2$. Moreover, to mimic the experimental conditions as closely as possible, the discretized height profiles were obtained from actual AFM images. More specifically, by using a cell size $\delta h$ (given in nanometers) in the vertical $z$-direction, the nanometer-scale heights of a given $128 \times 128$ AFM snapshot were: first subtracted from the average height $\langle h \rangle$ of that image; then divided by $\delta h$ and rounded to the nearest integer; and finally shifted by adding the integer part of ($100\,\mathrm{nm}/\delta h$). In this way, we constructed a system with approximately the same average thickness (i.e., $100\,\mathrm{nm}$) and surface features as the $\mathrm{Co}_{1-x}\mathrm{Tb}_{x}$ films. Subsequently, the transformed $128 \times 128$ height profile was rescaled in the horizontal ($x$ and $y$) directions to a $512 \times 512$ profile. This last step ensures that, by setting the cell size equal to $5\,\mathrm{nm} \times 5\,\mathrm{nm} \times \delta h$, the resulting system has a lateral size of $\approx 2.5\,\mu\mathrm{m}$, matching the original AFM snapshots. Therefore, our grid contains $512 \times 512 \times H_{\max}$ cells. Ideally, we should use a very small $\delta h$ to preserve all surface properties. In practice, however, we are limited by the available GPU memory, since $H_{\max}$ is inversely proportional to $\delta h$. For this reason, our main simulations were carried out with $\delta h = 0.5\,\mathrm{nm}$, and we verified that $\delta h = 1.0\,\mathrm{nm}$ yields similar results.

In all simulations, we set the parameters $\alpha = 0.3$, $\mathrm{pol} = 0.4$, and $D_{\mathrm{bulk}} = 3\times 10^{-3}\,\mathrm{J/m}^2$, along with out-of-plane anisotropy [$\mathrm{anisU} = \mathrm{vector}(0, 0, 1)$], following reference \cite{zhang2020formation}. In addition, the other simulation parameters were estimated from the hysteresis curves for the $\mathrm{Co}_{1-x}\mathrm{Tb}_{x}$ alloys (Fig.~\ref{fig:Fig5}), being: $M_{\mathrm{sat}} = 6.98\times 10^4\,\mathrm{A/m}$, $A_{\mathrm{ex}} = 1.0\times 10^{-11}\,\mathrm{J/m}$, and $Ku_1 = 2.98\times 10^4\,\mathrm{J/m}^3$ for $x = 0.22$; and $M_{\mathrm{sat}} = 5.48\times 10^4\,\mathrm{A/m}$, $A_{\mathrm{ex}} = 1.0\times 10^{-11}\,\mathrm{J/m}$, and $Ku_1 = 1.61\times 10^4\,\mathrm{J/m}^3$ for $x = 0.28$.

\begin{figure}[tb!]
\centering
\includegraphics[width=\linewidth]{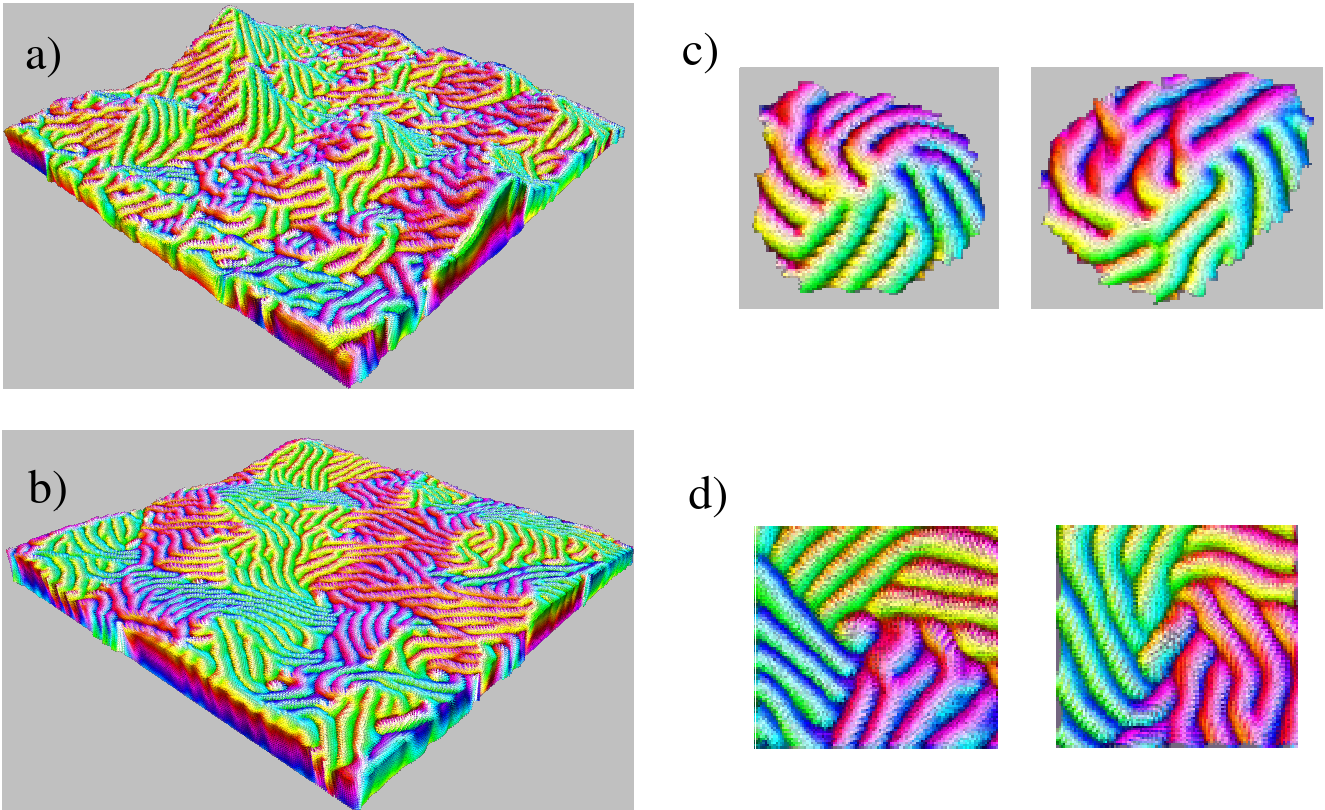}
\caption{\label{fig:FigSim1}[(a)--(b)] Magnetic ground states obtained from MuMax3 simulations for $\mathrm{Co}_{1-x}\mathrm{Tb}_{x}$ alloys with (a) $x = 0.22$ and (b) $x = 0.28$. Top views of typical stripe domain configurations at the surface mounds and at the surface valleys are shown in panels (c) and (d), respectively.}
\end{figure}

Figures~\ref{fig:FigSim1}a and~\ref{fig:FigSim1}b present examples of ground state configurations obtained from such simulations, where one sees that their surfaces are characterized by stripe domains. (In order to highlight the surface behavior, the bottom part of the $100\,\mathrm{nm}$ thick samples was truncated so that only a $5\,\mathrm{nm}$ thick layer remained below the rough top surface.) As a consequence of the surface roughness, the magnetic domains form interesting patterns, with stripes having the same dominant colors (related to spins pointing in the same directions) tending to meander side-by-side until they eventually meet domains with stripes in different directions and disappear. Interestingly, these domains climb the surface mounds in a way that stripes with different directions meet at their top parts, as shown in Figure~\ref{fig:FigSim1}c. As demonstrated in Figure~\ref{fig:FigSim1}d, the surface valleys also act as ``singular regions'' where stripe domains with different directions meet and disappear. These results likely explain why the experimentally observed magnetic domains are shifted in relation to the surface mounds and appear to be divided at the mounds' top, as found in the previous section (see Figure~\ref{fig:FigAFMxMFM}).

\begin{figure}[tb!]
\centering
\includegraphics[width=\linewidth]{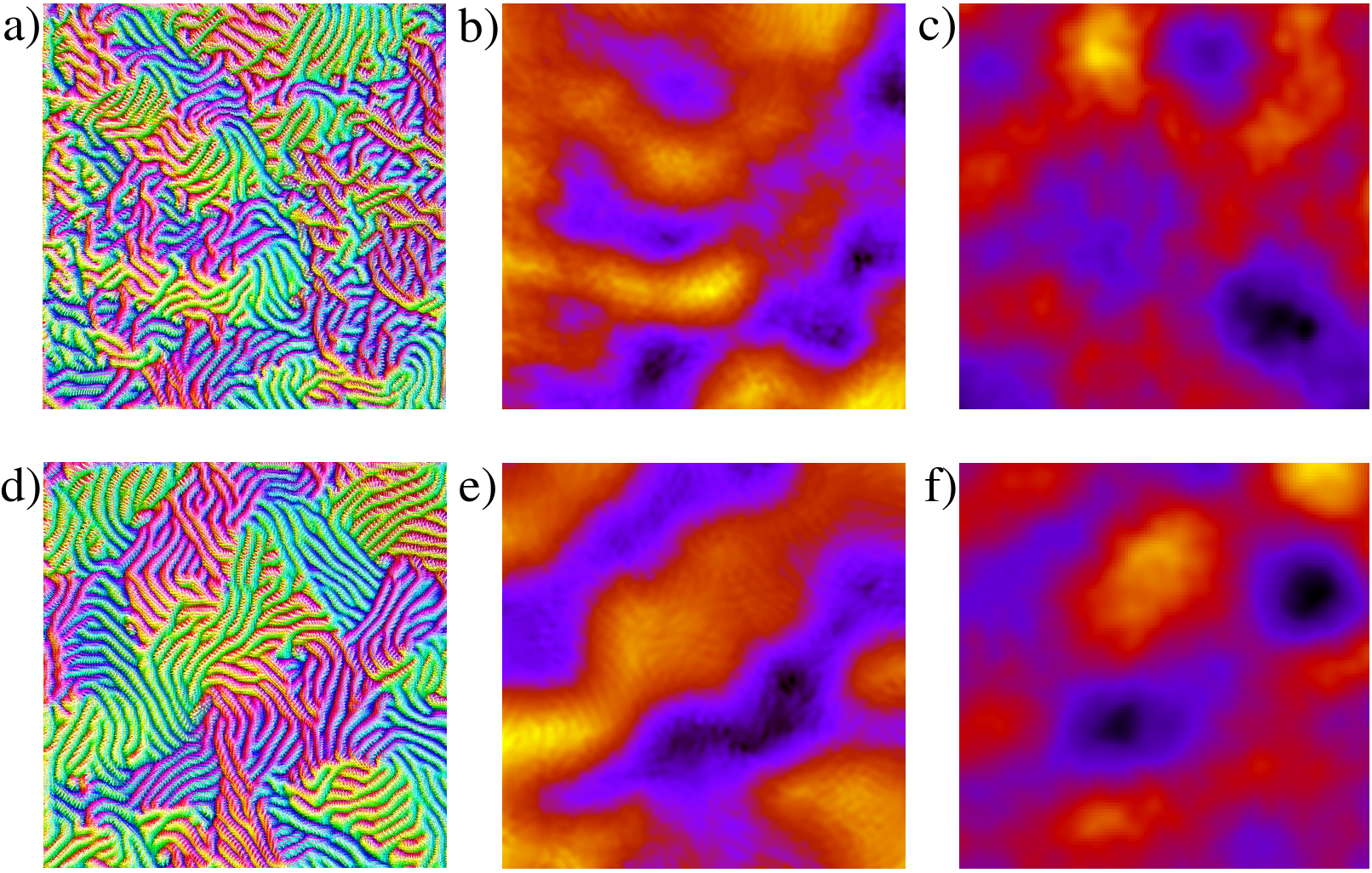}
\caption{\label{fig:FigSim2}Panels (a) and (d) show the top view of the ground state configurations depicted in Figs.~\ref{fig:FigSim1}(a) and \ref{fig:FigSim1}(b), respectively. The coarse-grained and color-transformed images extracted from such top views are presented in (b) and (e). The experimental MFM images corresponding to these surface regions are displayed in (c) and (f). Results in the top row are for $\mathrm{Co}_{1-x}\mathrm{Tb}_{x}$ alloys with $x = 0.22$ and those in the bottom row for $x = 0.28$.}
\end{figure}

The patterned structure of the simulated stripe domains can be better appreciated in Figures~\ref{fig:FigSim2}a and~\ref{fig:FigSim2}d, which show the top view of the 3D configurations presented in Figures~\ref{fig:FigSim1}a and~\ref{fig:FigSim1}b. In order to facilitate a direct comparison of these patterns with the experimental MFM contrasts, we have coarse-grained them to generate standardized $128 \times 128$ surface representations (as in the snapshots extracted from the experiments), where the original images underwent a localized spatial averaging and downsampling process. Specifically, using custom Python scripts (utilizing the NumPy, SciPy, and Pillow libraries), a localized moving average was first applied to the source images (i.e., Figures~\ref{fig:FigSim2}a and~\ref{fig:FigSim2}d) to smooth their high-resolution features. The smoothed RGB color channels were then converted into a scalar ``height'' field using standard perceptual luminance weighting: $(0.299R + 0.587G + 0.114B)$. Finally, this continuous intensity field was resampled to a target grid of $128 \times 128$ cells using bilinear interpolation. This procedure effectively mapped the original complex visual data onto a simplified $128 \times 128$ numerical ``surface'' profile.

The outcomes of this procedure, applied to the domains shown in Figures~\ref{fig:FigSim2}a and~\ref{fig:FigSim2}d, are depicted in Figures~\ref{fig:FigSim2}b and~\ref{fig:FigSim2}e, respectively. A close look at these images reveals a clear correspondence between the magnetic domains with dark colors (mainly pink and dark blue) [bright colors (mainly light green and blue)] and regions with low [high] intensities in the mapped ``surfaces''. We remark that this coarse-graining procedure serves as a robust phenomenological approximation of an MFM measurement. Experimentally, the MFM signal arises from the interaction between the tip and the sample's stray field, a process that mathematically mimics a spatial convolution. Because the tip has a finite magnetic volume and scans at a constant lift height above the surface (for instance, $100\,\mathrm{nm}$ was used here), the physical measurement acts inherently as a spatial filter. Namely, the tip primarily detects broader, macroscopic magnetic domain clusters, suppressing short-range spin fluctuations. By applying a spatial moving average to the high-resolution simulated magnetization data, our mathematical procedure replicates this physical blurring effect.

Figures~\ref{fig:FigSim2}c and~\ref{fig:FigSim2}f display the experimental MFM contrasts relative to the surface regions used as inputs in the simulations to obtain the other data in this figure. A high similarity is observed between Figures~\ref{fig:FigSim2}e and~\ref{fig:FigSim2}f for $\mathrm{Co}_{1-x}\mathrm{Tb}_{x}$ with $x = 0.28$, while the magnetic contrasts in \ref{fig:FigSim2}b and \ref{fig:FigSim2}c (for $x = 0.22$) also share some resemblance. These visual observations are confirmed by the Pearson correlation coefficients, calculated by defining $h$ in Eq.~(\ref{PearsonCC}) as the ``height'' of the coarse-grained $128 \times 128$ ``surfaces'' and $m$ as the intensity of the corresponding $128 \times 128$ MFM snapshots. Indeed, they yield $r = 0.14(4)$ for $x = 0.28$, and $r = -0.06(5)$ for $x = 0.22$. Although this suggests only a low (or even nonexistent) correlation between the actual and simulated magnetic micrographs, this is likely due to a spatial shift in the locations of the maximal (and minimal) regions between both images, as discussed above, at least in the case of $x = 0.28$. Regardless, it is evident that the coarse-grained domains obtained in the simulations share similar dimensions and overall morphological shapes as the experimental ones.


\section{Electronic Structure and Microscopic Origin of Magnetic Ordering}
\label{sec:electronic}

Our experimental results identify the $20\text{--}30~\mathrm{at.}\%$ Tb range as central to the magnetic response of $\mathrm{Co}_{1-x}\mathrm{Tb}_{x}$ films, where robust PMA and reduced net magnetization signal proximity to magnetic compensation. The EDS-determined compositions $\mathrm{Co}_{0.78}\mathrm{Tb}_{0.22}$ and $\mathrm{Co}_{0.72}\mathrm{Tb}_{0.28}$ closely match the nominal stoichiometries of the rhombohedral ($R\bar{3}m$) intermetallics $\mathrm{Tb}_{2}\mathrm{Co}_{7}$ ($22.2~\mathrm{at.}\%$ Tb) and $\mathrm{TbCo}_{3}$ ($25.0~\mathrm{at.}\%$ Tb), respectively. Because the electrodeposited films are macroscopically X-ray amorphous yet retain short-range atomic order within $5\text{--}12~\mathrm{nm}$ nanodomains [Fig.~\ref{fig:xrd_stem_fft}], we adopt these periodic compounds as local structural approximants rather than long-range crystalline models. Structural relaxation in the hexagonal setting reproduces experimental lattice parameters within $4\%$ (Table~S1 in the Supplementary Material).

\begin{figure}[!htbp]
    \centering
    \includegraphics[width=0.95\linewidth]{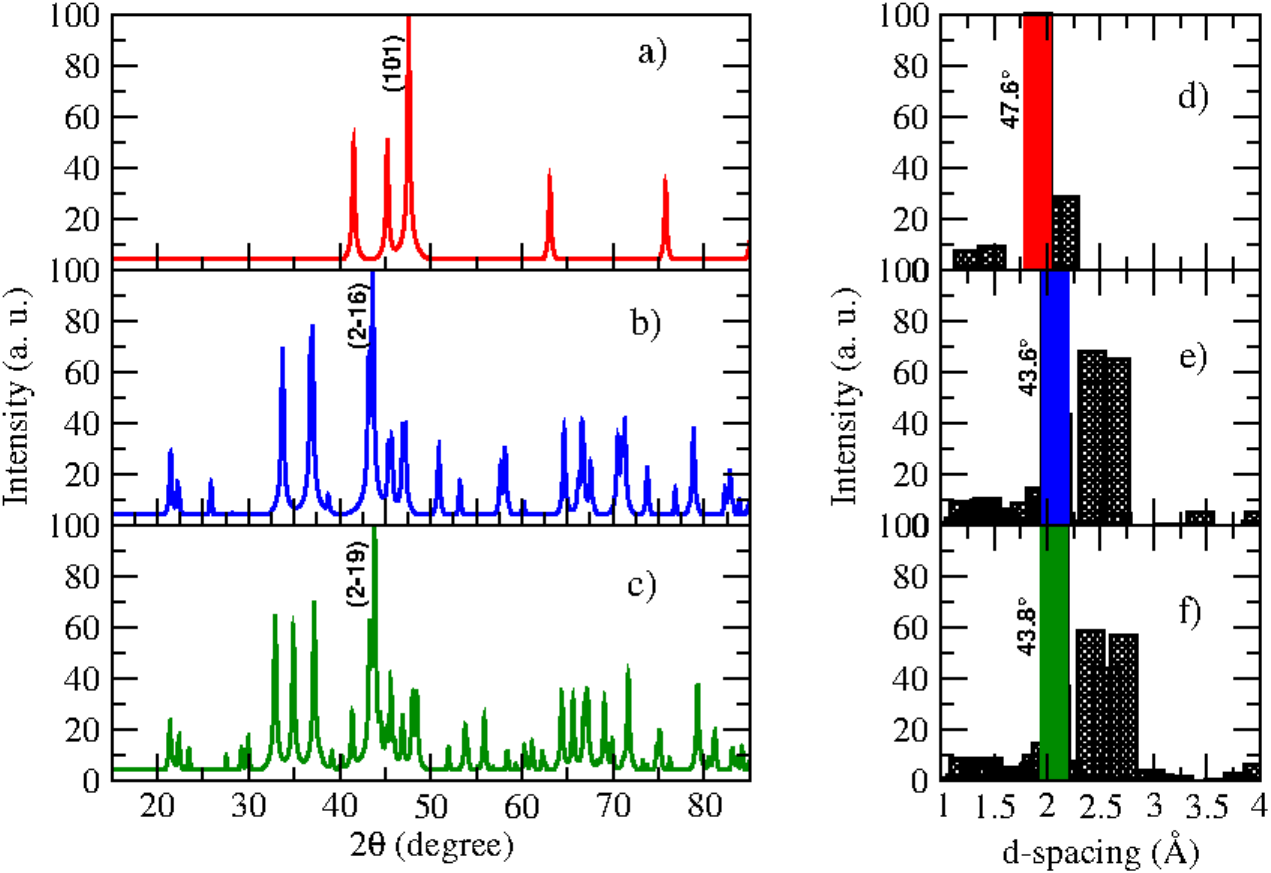}
    \caption{
    Simulated X-ray diffraction (XRD) patterns and corresponding $d$-spacing distributions for (a,d) hcp Co, (b,e) $\mathrm{TbCo}_{3}$, and (c,f) $\mathrm{Tb}_{2}\mathrm{Co}_{7}$, obtained from the relaxed crystal structures. Panels (a)--(c) show the calculated diffraction patterns as a function of $2\theta$, whereas panels (d)--(f) present the corresponding distributions of interplanar spacings.
    }
    \label{fig:TbCo-xrd}
\end{figure}

The simulated XRD patterns (Fig.~\ref{fig:TbCo-xrd}) exhibit dominant reflections in the $2\theta \approx 43^\circ\text{--}47^\circ$ window, corresponding to interplanar spacings of $1.91\text{--}2.07~\text{\AA}$ across hcp Co, $\mathrm{TbCo}_{3}$, and $\mathrm{Tb}_{2}\mathrm{Co}_{7}$, which reflect the characteristic first-neighbor $\mathrm{Co\text{--}Co}$ bond network. Notably, the $(2\bar{1}9)$ plane of $\mathrm{Tb}_{2}\mathrm{Co}_{7}$ and the $(2\bar{1}6)$ plane of $\mathrm{TbCo}_{3}$ yield $d \approx 2.06\text{--}2.07~\text{\AA}$, closely matching the $2.05\text{--}2.10~\text{\AA}$ spacings measured via STEM/2D FFT within the embedded nanodomains. Together with the broad diffraction features also observed in electrodeposited pure Co, this structural correspondence validates $\mathrm{Tb}_{2}\mathrm{Co}_{7}$ and $\mathrm{TbCo}_{3}$ as reliable local coordination references for interpreting the films' magnetic behavior.

Table~\ref{tab:magnetic_moments} compares the calculated ground-state ($T=0~\mathrm{K}$) atomic and total magnetic moments with bulk experimental data ($T=4.2~\mathrm{K}$) and semi-empirical room-temperature ($T=300~\mathrm{K}$) VSM estimates derived using the pure-Co reference film. In the DFT calculations, the total moment per formula unit includes the interstitial spin contribution:
\begin{equation}
M_{\mathrm{tot}} = n_{\mathrm{Tb}}M_{\mathrm{Tb}} + n_{\mathrm{Co}}\langle M_{\mathrm{Co}}\rangle + M_{\mathrm{int}},
\end{equation}
with $M_{\mathrm{int}} = +1.28$ and $+0.60~\mu_{\mathrm{B}}/\mathrm{f.u.}$ for $\mathrm{Tb}_{2}\mathrm{Co}_{7}$ and $\mathrm{TbCo}_{3}$, respectively.

\begin{table*}[!htbp]
\centering
\caption{
Electronic and magnetic properties of $\mathrm{Tb}_{2}\mathrm{Co}_{7}$ and $\mathrm{TbCo}_{3}$, compared with bulk experimental data and room-temperature VSM estimates. Magnetic moments are given in $\mu_{\mathrm{B}}$.
}
\label{tab:magnetic_moments}

\scriptsize
\renewcommand{\arraystretch}{1.2}
\setlength{\tabcolsep}{4pt}

\begin{tabular}{lcccccc}
\toprule
& \multicolumn{2}{c}{Bulk exp.}
& \multicolumn{2}{c}{DFT ($T=0$~K)}
& \multicolumn{2}{c}{VSM ($T=300$~K)} \\
\cmidrule(lr){2-3}
\cmidrule(lr){4-5}
\cmidrule(lr){6-7}
Property
& $\mathrm{Tb}_{2}\mathrm{Co}_{7}$
& $\mathrm{TbCo}_{3}$
& $\mathrm{Tb}_{2}\mathrm{Co}_{7}$
& $\mathrm{TbCo}_{3}$
& $\mathrm{Co}_{0.78}\mathrm{Tb}_{0.22}$
& $\mathrm{Co}_{0.72}\mathrm{Tb}_{0.28}$ \\
\midrule
Electronic state
& Metallic & Metallic
& Metallic & Metallic
& Metallic & Metallic \\
\midrule
$T$ (K)
& 4.2 & 4.2
& 0 & 0
& 300 & 300 \\
$\langle M_{\mathrm{Co}}\rangle$ ($\mu_{\mathrm{B}}/\mathrm{atom}$)
& $-1.15$ to $-1.30$
& $-1.10$ to $-1.20$
& $-1.17$ & $-1.10$
& $-1.60$ to $-1.69$
& $-1.60$ to $-1.69$ \\
$M_{\mathrm{Tb}}$ ($\mu_{\mathrm{B}}/\mathrm{atom}$)
& $8.00$ to $8.60$
& $8.00$ to $8.30$
& $7.46$ & $7.47$
& $3.94$ to $4.24$
& $4.25$ to $4.55$ \\
$M_{\mathrm{tot}}/\mathrm{f.u.}$ ($\mu_{\mathrm{B}}$)
& $8.01$ to $8.30$
& $3.40$ to $4.70$
& $8.01$ & $4.77$
& $-3.33$ & $\approx 0$ \\
\bottomrule
\end{tabular}
\end{table*}

The calculated average Co moments ($-1.17$ and $-1.10~\mu_{\mathrm{B}}/\mathrm{atom}$ for $\mathrm{Tb}_{2}\mathrm{Co}_{7}$ and $\mathrm{TbCo}_{3}$, respectively) align antiparallel to the Tb sublattice and fall squarely within the experimental bulk intervals ($-1.15$ to $-1.30$ and $-1.10$ to $-1.20~\mu_{\mathrm{B}}/\mathrm{atom}$). Although site-resolved Co moments vary from $-0.87$ to $-1.32~\mu_{\mathrm{B}}/\mathrm{atom}$ across inequivalent crystallographic sites (Table~S2 in the Supplementary Material), their weighted averages remain stable. Meanwhile, the localized Tb moments ($7.46\text{--}7.47~\mu_{\mathrm{B}}/\mathrm{atom}$) are nearly insensitive to stoichiometry and lie slightly below the bulk values ($8.00\text{--}8.60~\mu_{\mathrm{B}}/\mathrm{atom}$), reflecting the sensitivity of projected $4f$ states to orbital contributions within the LSDA+$U$+SOC framework. Consequently, the total calculated moments drop from $8.01~\mu_{\mathrm{B}}/\mathrm{f.u.}$ in $\mathrm{Tb}_{2}\mathrm{Co}_{7}$ to $4.77~\mu_{\mathrm{B}}/\mathrm{f.u.}$ in $\mathrm{TbCo}_{3}$, reproducing both the low-temperature bulk values and the experimental VSM trend toward magnetic compensation near $27\text{--}28~\mathrm{at.}\%$ Tb (where $M_{\mathrm{tot}}$ decreases from $-3.33~\mu_{\mathrm{B}}/\mathrm{f.u.}$ at $x=0.22$ to $\approx 0$ at $x=0.28$, accompanied by enhanced out-of-plane coercivity in Figs.~\ref{fig:Fig5}b and~\ref{fig:Fig5}c). Because the DFT results describe ideal periodic crystals at $T=0~\mathrm{K}$ without thermal spin fluctuations or structural disorder, their agreement with room-temperature VSM data lies in capturing the ferrimagnetic sublattice competition rather than exact absolute magnitudes.

\begin{figure}[htb]
    \centering
   \includegraphics[width=0.95\linewidth]{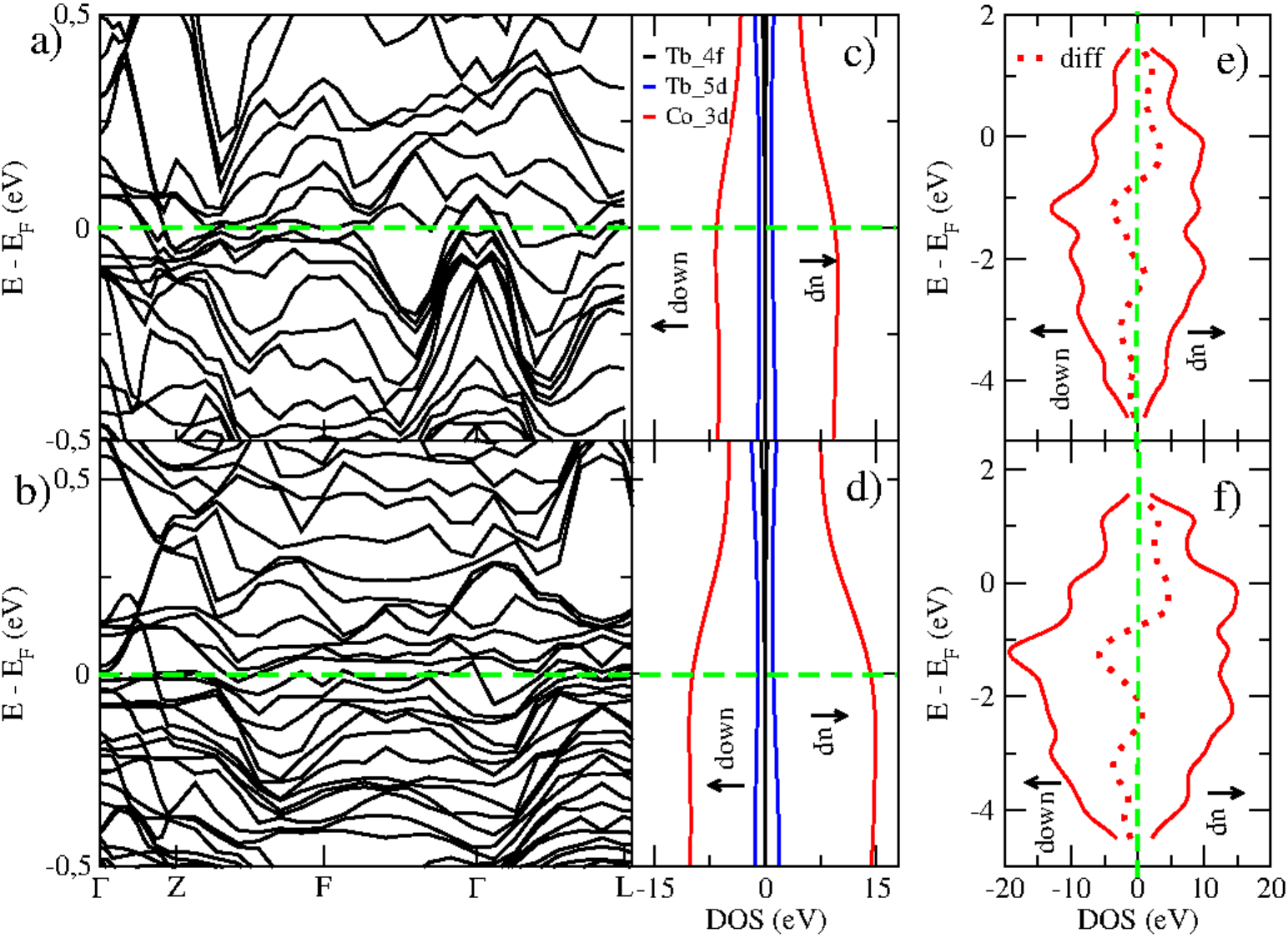}
    \caption{Spin-resolved electronic band structures and orbital-projected density of states (PDOS) of the $\mathrm{TbCo}_3$ [panels (a, c, e)] and $\mathrm{Tb}_2\mathrm{Co}_7$ [panels (b, d, f)] crystalline approximants obtained from non-collinear $\mathrm{LSDA}+U+\mathrm{SOC}$ calculations ($T = 0\text{ K}$) along the $\Gamma\text{--}\mathrm{Z}\text{--}\mathrm{F}\text{--}\Gamma\text{--}\mathrm{L}$ high-symmetry path. Panels (a, b) show the band dispersion within $[-0.5, +0.5]\text{ eV}$; panels (c, d) display the orbital-resolved PDOS ($\mathrm{Tb}\text{ }4f$, $\mathrm{Tb}\text{ }5d$, and $\mathrm{Co}\text{ }3d$) within $[-0.5, +0.5]\text{ eV}$; and panels (e, f) present the spin-resolved $\mathrm{Co}\text{ }3d$ PDOS over $[-4.5, +2.0]\text{ eV}$, where the dotted curve denotes the net spin polarization ($\mathrm{PDOS}_\uparrow - \mathrm{PDOS}_\downarrow$). The Fermi level ($E_F$) is set to zero, and spin-up ($\uparrow$, right) and spin-down ($\downarrow$, left) channels are referenced to the global quantization axis defined by the Tb sublattice.}
    \label{fig:bands}
\end{figure}

Figure~\ref{fig:bands} illustrates the spin-resolved electronic band structures and orbital-projected density of states (PDOS) of $\mathrm{TbCo}_3$ [panels (a, c, e)] and $\mathrm{Tb}_2\mathrm{Co}_7$ [panels (b, d, f)] along the $\Gamma\text{--}\mathrm{Z}\text{--}\mathrm{F}\text{--}\Gamma\text{--}\mathrm{L}$ path. Both approximants exhibit metallic character with multiple dispersive bands crossing the Fermi level ($E_F$) [panels (a, b)], where $\mathrm{Tb}_2\mathrm{Co}_7$ displays a denser band manifold due to its larger primitive cell (14 Co atoms versus 9 in $\mathrm{TbCo}_3$). Across $[-0.5, +0.5]\text{ eV}$ [panels (c, d)], the states near $E_F$ are dominated by itinerant $\mathrm{Co}\text{ }3d$ orbitals, which show a pronounced exchange splitting over $[-4.5, +2.0]\text{ eV}$ [panels (e, f)]. Although the instantaneous spin difference ($\mathrm{PDOS}_\uparrow - \mathrm{PDOS}_\downarrow$, dotted curves) becomes positive right at $E_F$ due to a minority-spin peak, the broad occupied spin-down excess between $-4.0$ and $-0.4\text{ eV}$, more pronounced in $\mathrm{Tb}_2\mathrm{Co}_7$, yields a net negative integrated polarization below $E_F$ ($\langle M_{\mathrm{Co}} \rangle = -1.17$ and $-1.10\text{ }\mu_B/\text{atom}$), consistent with Table~\ref{tab:magnetic_moments} and Table~S2 in the Supplementary Material.

This persistent $\mathrm{Co}\text{ }3d$ metallic bandwidth stems from the preserved first-neighbor $\mathrm{Co\text{--}Co}$ network ($1.91\text{--}2.07\text{ \AA}$) and alternating $\mathrm{CaCu}_5$- and $\mathrm{MgZn}_2$-type structural blocks along the $c$-axis, which maintain continuous band dispersion at $E_F$ across both stoichiometries despite local site-to-site moment variations (Table~S2 in the Supplementary Material). Conversely, strong intra-atomic Coulomb correlations ($U_{\mathrm{eff}} = 7.0\text{ eV}$) keep the $\mathrm{Tb}\text{ }4f$ states tightly localized away from $E_F$ [black curves in panels (c, d)], acting as a rigid magnetic anchor ($M_{\mathrm{Tb}} \approx 7.46\text{--}7.47\text{ }\mu_B/\text{atom}$). Because direct $4f\text{--}3d$ overlap is negligible, delocalized $\mathrm{Tb}\text{ }5d$ states, which hybridize continuously with $\mathrm{Co}\text{ }3d$ bands across $E_F$ [blue curves in panels (c, d)], serve as an exchange bridge via the indirect $4f\text{--}5d\text{--}3d$ coupling mechanism, locking the antiparallel alignment between the Tb and Co sublattices.

These electronic features clarify the microscopic origin of the magnetic compensation near $27\text{--}28\text{ at.}\%\text{ Tb}$: rather than a collapse of Co polarization, the reduction in net magnetization from $\mathrm{Tb}_2\mathrm{Co}_7$ to $\mathrm{TbCo}_3$ arises from the stoichiometric counterbalance between an increasing fraction of rigid $\mathrm{Tb}\text{ }4f$ moments and the preserved, exchange-split $\mathrm{Co}\text{ }3d$ sublattice. Simultaneously, spin--orbit coupling links the unquenched orbital moment of the $\mathrm{Tb}\text{ }4f$ states to the local crystal field and transmits this single-ion anisotropy to the Co network through the $4f\text{--}5d\text{--}3d$ bridge, driving the robust PMA and enhanced coercivity observed experimentally near compensation.

\section{Conclusions}

In summary, we have demonstrated a controllable, room-temperature electrochemical route for synthesizing $\mathrm{Co}_{1-x}\mathrm{Tb}_{x}$ thin films on $\mathrm{Si(111)}$ substrates across a broad compositional range ($0 \le x \le 0.65$) by tuning the applied potentiostatic potential. Grazing-incidence X-ray diffraction and cross-sectional STEM-BF/2D FFT analyses reveal that the deposited films consist of ultrafine crystalline nanodomains ($5\text{--}12\,\mathrm{nm}$, $d \approx 2.05\text{--}2.10\,\text{\AA}$) embedded within a predominantly amorphous matrix above a $\sim 3.5\,\mathrm{nm}$ native $\mathrm{SiO}_2$ interlayer. VSM and MFM measurements establish a clear composition-driven magnetic transition, where robust perpendicular magnetic anisotropy (PMA) and reduced net magnetization emerge at intermediate compositions ($x = 0.22\text{--}0.28$) near magnetic compensation, contrasting with the in-plane anisotropy of Co-rich and Tb-rich films.

Combined AFM/MFM spatial cross-correlation and GPU-accelerated MuMax3 micromagnetic simulations further reveal that the electrochemically induced mounded surface topography actively pins magnetic domain boundaries at peak tops. Complementarily, non-collinear $\mathrm{LSDA}+U+\mathrm{SOC}$ calculations on $\mathrm{Tb}_2\mathrm{Co}_7$ and $\mathrm{TbCo}_3$ crystalline approximants confirm that preserved short-range local coordination sustains metallic $\mathrm{Co}\text{ }3d$ conduction bands coupled antiferromagnetically to localized $\mathrm{Tb}\text{ }4f$ moments via an indirect $4f\text{--}5d\text{--}3d$ exchange bridge, transmitting single-ion anisotropy to the Co sublattice. Together, these findings highlight potentiostatic electrodeposition as a versatile, low-cost strategy for tailoring magnetic anisotropy and domain architecture in rare-earth--transition-metal thin films for spintronic applications.


\begin{acknowledgments}
The authors acknowledge the financial support from the INCT project \textit{Advanced Quantum Materials}, funded by the Brazilian agencies CNPq (Grant No. 408766/2024-7), FAPESP (Grant No. 2025/27091-3), and CAPES, as well as the support from the INCT \textit{SpinNanoMag}. We also thank the LCIS, SSL, LCTE, and the Electron Microscopy staff for the TEM measurements, and gratefully acknowledge the computational resources provided by the high-performance computing cluster at the Universidade Federal de Viçosa (UFV), along with support from CNPq, FAPEMIG, and Coordena\c{c}\~{a}o de Aperfei\c{c}oamento de Pessoal de N\'{i}vel Superior (CAPES).
\end{acknowledgments}

\bibliography{mybibfile}

\clearpage
\onecolumngrid

\setcounter{table}{0}
\setcounter{figure}{0}
\renewcommand{\theHtable}{S\arabic{table}}
\renewcommand{\theHfigure}{S\arabic{figure}}
\renewcommand{\thetable}{S\arabic{table}}
\renewcommand{\thefigure}{S\arabic{figure}}

\begin{center}
\Large\bfseries Supplementary Material: Composition-Driven Perpendicular Magnetic Anisotropy in Potentiostatically Electrodeposited $\mathrm{Co}_{1-x}\mathrm{Tb}_{x}$ Thin Films
\end{center}

\section*{Structural Parameters}

Table~\ref{tab:structural_parameters} compares the experimental and calculated structural parameters of hcp Co, $\mathrm{Tb}_{2}\mathrm{Co}_{7}$, and $\mathrm{TbCo}_{3}$. The calculated lattice constants show deviations below $4\%$ relative to the experimental reference values, supporting the structural consistency of the models used in the electronic and magnetic calculations.

\begin{table}[!htbp]
\centering
\caption{
Experimental and calculated structural parameters of Co, $\mathrm{Tb}_{2}\mathrm{Co}_{7}$, and $\mathrm{TbCo}_{3}$. Relative deviations are calculated with respect to the experimental values.
}
\label{tab:structural_parameters}

\small
\begin{tabular}{lccc}
\toprule
Parameter & Exp. & Calc. & Error (\%) \\
\midrule
\multicolumn{4}{c}{Co ($0.00~\mathrm{at.}\%$ Tb)$^{a}$} \\
\midrule
$a=b$ (\AA) & 2.51 & 2.51 & 0.0 \\
$c$ (\AA)   & 4.07 & 4.01 & 1.5 \\
$c/a$       & 1.62 & 1.60 & 1.2 \\
\midrule
\multicolumn{4}{c}{$\mathrm{Tb}_{2}\mathrm{Co}_{7}$ ($22.2~\mathrm{at.}\%$ Tb)$^{b}$} \\
\midrule
$a=b$ (\AA) & 5.01 & 4.83 & 3.6 \\
$c$ (\AA)   & 36.18 & 35.76 & 1.2 \\
$c/a$       & 7.22 & 7.40 & 2.5 \\
\midrule
\multicolumn{4}{c}{$\mathrm{TbCo}_{3}$ ($25.0~\mathrm{at.}\%$ Tb)$^{c}$} \\
\midrule
$a=b$ (\AA) & 5.00 & 4.85 & 3.0 \\
$c$ (\AA)   & 24.38 & 23.96 & 1.7 \\
$c/a$       & 4.88 & 4.94 & 1.2 \\
\bottomrule
\end{tabular}

\vspace{2mm}

\begin{minipage}{0.85\linewidth}
\footnotesize
$^{a}$ COD entry 9008492 (hexagonal Co, $P6_{3}/mmc$).\\
$^{b}$ COD entry 9008493 (rhombohedral $\mathrm{Tb}_{2}\mathrm{Co}_{7}$, $R\bar{3}m$, hexagonal setting).\\
$^{c}$ COD entry 9008494 (rhombohedral $\mathrm{TbCo}_{3}$, $R\bar{3}m$, hexagonal setting).\\
The number of formula units per hexagonal cell is $Z=2$ for Co, $Z=6$ for $\mathrm{Tb}_{2}\mathrm{Co}_{7}$, and $Z=3$ for $\mathrm{TbCo}_{3}$.
\end{minipage}
\end{table}

\section*{Site-Resolved Magnetic Moments and Electronic Charge in $\mathrm{Tb}_{2}\mathrm{Co}_{7}$ and $\mathrm{TbCo}_{3}$}

The site-resolved magnetic moments and electronic charge populations were calculated for all inequivalent crystallographic sites in the primitive rhombohedral cells at $T=0$~K. Both compounds contain alternating $\mathrm{CaCu}_{5}$-type and $\mathrm{MgZn}_{2}$-type structural blocks along the hexagonal $c$-axis.

The Tb moments remain nearly constant in both structures, whereas the Co moments exhibit noticeable site dependence, reflecting the greater sensitivity of the itinerant Co $3d$ polarization to its local coordination environment. Similarly, the projected electronic charge populations vary across crystallographic environments (with Co populations of $7.45~e$ in $\mathrm{Tb}_{2}\mathrm{Co}_{7}$ and $7.47~e$ in $\mathrm{TbCo}_{3}$, and Tb populations of $7.46~e$ and $8.56\text{--}8.67~e$, respectively). While these projected populations reflect differences in the electronic distribution within the atomic projection spheres rather than formal oxidation states, the resulting local magnetization-to-charge ratios ($M/q$) confirm a comparatively stable Tb polarization alongside a more environment-dependent Co contribution. The corresponding results are summarized in Table~\ref{tab:sm_mag_full}.

\begin{table}[!htbp]
\centering
\caption{
Site-resolved DFT magnetic moments and electronic charge properties at $T=0$~K (non-collinear LSDA+$U$+SOC) for the primitive rhombohedral cells of $\mathrm{Tb}_{2}\mathrm{Co}_{7}$ ($Z=2$~f.u./cell; 4 Tb and 14 Co atoms) and $\mathrm{TbCo}_{3}$ ($Z=3$~f.u./cell; 3 Tb and 9 Co atoms). Multiplicities are given in parentheses.
}
\label{tab:sm_mag_full}

\small
\renewcommand{\arraystretch}{1.15}
\begin{tabular}{lcc}
\toprule
Parameter
& $\mathrm{Tb}_{2}\mathrm{Co}_{7}$
& $\mathrm{TbCo}_{3}$ \\
\midrule
$T$ (K) & 0 & 0 \\
\midrule
\multicolumn{3}{l}{
\textit{Site-resolved Co moments ($\mu_{\mathrm{B}}/\mathrm{atom}$)}} \\
Site 1 & $-0.869\;(1)$ & $-0.90\;(1)$ \\
Site 2 & $-1.25\;(2)$ & $-1.28\;(2)$ \\
Site 3 & $-1.32\;(5)$ & $-1.08\;(6)$ \\
Site 4 & $-1.064\;(6)$ & --- \\
\midrule
$\langle M_{\mathrm{Co}}\rangle$ ($\mu_{\mathrm{B}}/\mathrm{atom}$)
& $-1.17$ & $-1.10$ \\
$M_{\mathrm{Tb}}$ ($\mu_{\mathrm{B}}/\mathrm{atom}$)
& $7.46$ & $7.47$ \\
$M_{\mathrm{tot}}/\mathrm{cell}$ ($\mu_{\mathrm{B}}$)
& $16.02$ & $14.31$ \\
$M_{\mathrm{tot}}/\mathrm{f.u.}$ ($\mu_{\mathrm{B}}$)
& $8.01$ & $4.77$ \\
\midrule
\multicolumn{3}{l}{
\textit{Electronic charge and local spin polarization}} \\
Co charge population ($e$)
& $7.45$ & $7.47\;(9)$ \\
Tb charge population ($e$)
& $7.46$ & $8.56\;(1),\,8.67\;(2)$ \\
$M_{\mathrm{Co}}/q_{\mathrm{Co}}$
& $-0.12\;(1),\,-0.17\;(2),$
  $-0.13\;(5),\,-0.14\;(6)$
& $-0.12\;(1),\,-0.17\;(2),$
  $-0.14\;(6)$ \\
$M_{\mathrm{Tb}}/q_{\mathrm{Tb}}$
& $0.87$ & $0.87$ \\
\bottomrule
\end{tabular}

\vspace{2mm}

\begin{minipage}{0.85\linewidth}
\footnotesize
The total magnetic moment per cell includes the interstitial spin density outside the atomic projection spheres. The average Co moment is calculated using the corresponding site multiplicities. $q$ denotes the calculated atomic charge population (in electrons), and $M/q$ is the corresponding local magnetization-to-charge ratio.
\end{minipage}
\end{table}

The site-resolved results confirm that the Co magnetic moments depend on the local crystallographic environment, while the Tb moments remain nearly unchanged. The weighted averages reproduce the values discussed in the main text and support the use of the two intermetallic structures as complementary references for the local magnetic behavior of $\mathrm{Co\text{--}Tb}$ alloys.

\end{document}